\documentclass[pdflatex,sn-mathphys-num]{sn-jnl}

\usepackage{graphicx}
\usepackage{amsmath,amssymb,amsfonts}
\usepackage{bm}
\usepackage{color}

\newcommand{\beq}{\begin{equation}}
\newcommand{\eeq}[1]{\label{#1}\end{equation}}
\def\be{\begin{equation}}
\def\ee{\end{equation}}
\def\bea{\begin{eqnarray}}
\def\eea{\end{eqnarray}}

\begin{document}
%%====================================================================

\title[Analytic solution for non-relativistic freezing-out gas]
      {Analytic solution for non-relativistic freezing-out gas}

%% Single author: use \author* to mark the corresponding author
\author*[1]{\fnm{Volodymyr} \sur{Magas}}\email{vladimir@fqa.ub.edu}

\affil*[1]{%
  \orgdiv{Departament de F\'isica Qu\`antica i Astrof\'isica
          and Institut de Ci\`encies del Cosmos (ICCUB)},
  \orgname{Universitat de Barcelona},
  \orgaddress{%
    \street{Mart\'i i Franqu\`es 1},
    \city{Barcelona},
    \postcode{08028},
    \country{Spain}}}

\abstract{%
A new analytical solution to the Boltzmann transport equation for a
gradually freezing-out non-relativistic gas is presented and
discussed.  We demonstrate analytically how the number of interacting
particles decreases over time while the fraction of frozen-out gas
increases, resulting in total
freeze-out as $t \rightarrow \infty$.  This simple analytical
model of freeze-out may help researchers in astrophysics and
heavy-ion collisions better understand this phenomenon.}


\maketitle

%%====================================================================
\section{Introduction and motivation}\label{s1}
%%====================================================================

The purpose of this article is to present and analyze a new
analytical solution to the Boltzmann transport equation (BTE) for a
gradually freezing-out non-relativistic gas and, for the first time,
to determine the analytical distribution of the frozen-out
non-relativistic matter.

The need to simulate the freeze-out (FO) process arose from attempts
to apply hydrodynamical models to simulations of matter produced in
relativistic heavy-ion collisions.  Indeed, strong collective flow
patterns have been observed in the motion of hadrons produced in these
collisions, which suggests that fluid dynamics is the most suitable
approach during the intermediate stages of the reaction.  However,
sooner or later, the matter becomes so dilute that hadrons cease
interacting with one another (via the strong interaction) and stream
freely towards detectors.  This FO stage is essentially the final
part of the collision process and the main source of the observables.

Generally speaking, relativistic heavy-ion collisions are not the
only context where the FO process occurs.  One can envision various
astrophysical applications, such as supernova explosions.
Furthermore, particles that interact only via the weak interaction
should freeze out much faster.  This applies to neutrinos or dark
matter candidates, such as weakly interacting massive particles
(WIMPs).  Moreover, WIMPs can be treated non-relativistically; thus,
the analytical solution presented here is not a purely academic
exercise and may find direct practical applications.
Beyond these specific contexts, analytical toy models — however
idealised — have historically been indispensable for building physical
intuition about complex non-equilibrium phenomena.  The model presented
here provides, for the first time, explicit closed-form expressions for
the time evolution of the interacting and frozen-out fractions, their
local densities, currents, and momentum spectra, allowing one to explore
parametric dependencies without recourse to numerical simulations.

Physically, the evolution of dilute matter, and correspondingly the
FO process, should be described via the Boltzmann Transport Equation
(BTE), which is derived precisely for such systems (see, for example,
\cite{Kogan,Landau_T10}).  Therefore, many groups currently simulating
relativistic heavy-ion collisions successfully use the so-called
hybrid approach; i.e., they couple their relativistic hydrodynamical
models to multi-hadron transport models based on the BTE, such as
UrQMD or SMASH, to simulate the freeze-out process.  Examples include
MUSIC+UrQMD \cite{Fu:2020oxj} and vHLLE+SMASH \cite{Schafer:2021csj}.

The BTE for the distribution function $f(t,\vec{r},\vec{p})$ in the
absence of external forces takes the well-known form:
\beq
\frac{d f(t,\vec{r},\vec{p})}{dt} =
F^{\mathrm{gain}}(t,\vec{r},\vec{p})
-F^{\mathrm{loss}}(t,\vec{r},\vec{p})\,,
\eeq{BTE1}
where the right-hand side contains the collision integral, decomposed
into gain and loss terms.  These terms quantify the number of
particles entering and leaving the phase-space point
$(t,\vec{r},\vec{p})$, respectively.  Both terms are integrals that
depend quadratically on the distribution function; thus, the BTE is a
nonlinear integro-differential equation, which is mathematically
challenging to solve.

However, Eq.~(\ref{BTE1}) can be significantly simplified if the
right-hand side is set to zero:
\beq
\left( \frac{\partial}{\partial t}
      + \frac{\vec{p}}{m} \cdot \vec{\nabla} \right)
f(t,\vec{r},\vec{p}) = 0\,,
\eeq{BTE}
where $m$ is the mass of the non-relativistic particles considered.
Physically, this occurs in two fundamentally different situations:
\begin{itemize}
  \item[(a)] \emph{Completely frozen-out gas:} in the absence of
    collisions both gain and loss terms are exactly zero.
  \item[(b)] \emph{Gas in equilibrium:} in this case
    $F^{\mathrm{gain}}(t,\vec{r},\vec{p})
    = F^{\mathrm{loss}}(t,\vec{r},\vec{p})$
    across the entire phase space.
\end{itemize}

Consequently, the frozen-out gas and the gas at equilibrium are
described mathematically by the same equation.  This is a significant
complication which, in the author's opinion, has led to considerable
confusion regarding the choice of post-FO distributions.  While such
a distribution must satisfy Eq.~(\ref{BTE}), it should not be an
equilibrium solution, as that corresponds to an entirely different
physical scenario.

Another complication, which we address here, is the current absence
of an analytical toy model for the FO process.  To date, only
equilibrium analytical solutions of the BTE have been presented in
the literature.  Consequently, when constructing an ansatz for a
post-FO distribution for data fitting, researchers have necessarily
relied on inhomogeneous yet thermal distributions, such as that of
\cite{csorgo}, or more specific distributions also derived from
equilibrated forms, such as the cut-J\"uttner
\cite{cut-Jutt,cut-Jutt-M1,cut-Jutt-M2,HIP-Magas-99} or cancelling-J\"uttner
\cite{cancel-Jutt} distributions.

Based on the aforementioned two physical scenarios corresponding to
homogeneous Eq.~(\ref{BTE}), it is natural to decompose the
distribution function at each space-time point into two parts:
\beq
f(t,\vec{r},\vec{p})
  = f_{\mathrm{int}}(t,\vec{r},\vec{p})
  + f_{\mathrm{free}}(t,\vec{r},\vec{p})\,,
\eeq{2comp}
where the first, `interacting' term,
$f_{\mathrm{int}}(t,\vec{r},\vec{p})$, describes the fraction of the
system that will continue to interact after the given time $t$, while
the second, `free' term, $f_{\mathrm{free}}(t,\vec{r},\vec{p})$,
describes particles that will never interact again after time $t$.
Naturally, this implies that
the interacting part of the gas remains in equilibrium at all times,
although its parameters, such as particle density, temperature and
flow velocity, may vary during the evolution.
Splitting the distribution function into equilibrium and frozen-out
parts is not a new concept; it forms the basis of the continuous
emission models \cite{cont_emission1,cont_emission2,HIP-Magas-99} and of the
hydro-kinetic approach \cite{sinyukov}. Within these approaches the decomposition is usually done via introduction and modeling of the so-called escape probability:   
\beq
f_{\mathrm{free}}(t,\vec{r},\vec{p})=
 \mathcal{P}_{\rm esc}(t,\vec r,\vec p)\, f(t,\vec{r},\vec{p})
\,.
\eeq{Pesc}

The equilibrated non-relativistic distribution should be presented in
the following form:
\beq
f(t,\vec{r},\vec{p}) =
  \frac{n(\vec{r},t)}{\left(2\pi mT(\vec{r},t)\right)^{3/2}}
  \exp{\!\left(-\frac{\left[\vec{p}-m\vec{v}(\vec{r},t)\right]^2}
              {2mT(\vec{r},t)} \right)}\,,
\eeq{nr_sol}
where $n(\vec{r},t)$ is the local particle density,
$T(\vec{r},t)$ is the local gas temperature, and
$\vec{v}(\vec{r},t)$ is the local flow velocity.

The BTE in the form of Eq.~(\ref{BTE}) is simple enough that we can
immediately write down its general solution.  If, at the initial
moment $t=0$, the distribution function has the form
$f_0(\vec{r},\vec{p})$, then at any subsequent time $t$ the solution
is:
\beq
f(t,\vec{r},\vec{p}) =
  f_{0}\!\left(\vec{r}-\frac{\vec{p}}{m}t,\,\vec{p}\right)\,.
\eeq{nr_BTE_sol}
Obviously, the initial gas distribution $f_0(\vec{r},\vec{p})$ must
also satisfy Eq.~(\ref{BTE}); by choosing $f_0$ in equilibrium form,
Eq.~(\ref{nr_sol}), we discuss the evolution of an interacting gas
that is initially in equilibrium.

It is possible to find initial distribution functions
$f_0(\vec{r},\vec{p})$ such that the system will expand while
maintaining equilibrium at all times.  Such an ansatz, constructed as
a product of two Gaussian distributions, was presented in
Ref.~\cite{csorgo}:
\beq
f_0(\vec{r},\vec{p})=n_0(\vec{r})\,g_0(\vec{p},\vec{r})\,,
\eeq{f0_old}
where
\beq
n_0(\vec{r})=\frac{N_0}{(2\pi R_0^2)^{3/2}}
  \exp\!\left(-\frac{\vec{r}^{\,2}}{2 R_0^2}\right)\,,
\eeq{rr_old}
\beq
g_0(\vec{p},\vec{r})=\left(\frac{1}{2\pi m T_0}\right)^{3/2}
  \exp\!\left(-\frac{\left[\vec{p}-mu_0 \vec{r}/R_0\right]^2}
              {2 m T_0}\right)\,,
\eeq{gg}
with $N_0$ the number of particles in the system, $T_0$ the initial
temperature of the gas, $\vec{v}_0(\vec{r})=u_0 \vec{r}/R_0$ the
initial radial flow velocity,\footnote{This initial flow velocity
should be treated with care, since for any $u_0\ne 0$ such a
non-relativistic distribution will formally generate velocities that
exceed the speed of light at $r\gg R_0$.} and $R_0$ the Gaussian
radius of the system at $t=0$.

Using Eq.~(\ref{nr_BTE_sol}) one can determine the space-time
evolution of the aforementioned distribution function.  With some
algebra, it can be shown that it corresponds to the equilibrium form,
Eq.~(\ref{nr_sol}), at all times with the following definitions:
\begin{equation}
n ({\vec r},t) =
  \frac{N_0}{\left(2\pi R^2(t)\right)^{3/2}}
  \exp\!\left(-\frac{\vec{r}^{\,2}}{2R^2(t)}\right)\,,
\label{20}
\end{equation}
\begin{equation}
R^2(t) = R_0^2\,\beta(t)\,,
\label{21}
\end{equation}
\begin{equation}
T({\vec r},t)=T(t) = T_0/\beta(t)\,,
\label{23}
\end{equation}
\beq
\vec{v}(\vec{r},t) = u(t)\,\frac{\vec{r}}{R(t)}\,,
\eeq{flow_vel}
\begin{equation}
u(t) = \frac{\dot{\beta}(t)}{2\beta(t)}\,R(t)
     = \frac{u_0 R_0}{R(t)} + \frac{T_{\mathrm{eff}}\cdot t}{mR(t)}\,,
\label{18}
\end{equation}
\beq
T_{\mathrm{eff}}=T_0+mu_0^2=T(t)+mu^2(t)\,,
\eeq{Teff}
\begin{equation}
\beta(t) = \left(1+\frac{u_0 t}{R_0}\right)^{\!2}
           + \frac{T_0 t^2}{m R_0^2}\,.
\label{19}
\end{equation}

The model of Ref.~\cite{csorgo} is highly instructive; it allows one
to see explicitly how a thermal gas expands (Eq.~(\ref{21})), cools
down (Eq.~(\ref{23})), and gradually develops a Hubble-like flow,
even when starting with zero initial flow velocity (i.e., without an
initial ``bang'').  Using Eqs.~(\ref{flow_vel}) and (\ref{18}), the
radial flow velocity at late times is:
\beq
\vec{v}(\vec{r},t) = \frac{\dot{\beta}(t)}{2\beta(t)}\,\vec{r}
                   \sim \frac{\vec{r}}{t}\,,
\quad t\rightarrow\infty\,.
\eeq{hubble}
However, such a solution does not describe the freeze-out of the
matter.  The system remains in local thermal equilibrium throughout
its entire kinetic evolution; thus the free component of
Eq.~(\ref{2comp}), $f_{\mathrm{free}}$, remains zero, even as
$t\rightarrow\infty$.

It is also worth noting that the momentum spectrum of the distribution
function, which is a solution to the homogeneous BTE
(Eq.~(\ref{nr_BTE_sol})), is time-independent.  This can be verified
straightforwardly:
\beq
\frac{dN}{d^3\vec{p}}
  = \int d^3r\,f_0\!\left(\vec{r}-\frac{\vec{p}}{m}t,\vec{p}\right)
  = \left.\int d^3r'\,f_0(\vec{r}',\vec{p})\right|_
    {\vec{r}'=\vec{r}-\frac{\vec{p}}{m}t}\,.
\eeq{N_p}
For non-interacting frozen-out matter this is an expected result;
however, it also holds for matter that is expanding while maintaining
equilibrium.  For the solution of Ref.~\cite{csorgo}, for instance,
the momentum spectrum is:
\beq
\frac{dN}{d^3\vec{p}} =
  \frac{N_0}{\left(2\pi m\,T_{\mathrm{eff}}\right)^{3/2}}
  \exp\!\left(-\frac{\vec{p}^{\,2}}{2m\,T_{\mathrm{eff}}}\right)\,.
\eeq{N_p_Csorgo}
Thus, although the gas expands with strong radial flow and its
temperature decreases over time (Eqs.~(\ref{18},\,\ref{23})), the
observed momentum distribution is always thermal, with a constant
effective temperature $T=T_{\mathrm{eff}}$ and zero flow velocity.

This does not imply that the matter is non-interacting, as suggested
in Ref.~\cite{csorgo}; the explanation lies in the time-delay effect:
at time $t$, we are actually probing particles that interacted at an
earlier time $t_{\mathrm{last}}$, at a distance
$\Delta\vec{r}=-\frac{\vec{p}}{m}(t-t_{\mathrm{last}})$.

%%====================================================================
\section{New solution of the Boltzmann Transport Equation}\label{s2}
%%====================================================================

In this article we propose a new analytical initial distribution
function $\tilde{f}_0(\vec{r},\vec{p})$ for a non-relativistic
Maxwell-Boltzmann gas, such that, evolving according to the BTE, the
system will simultaneously expand, cool down, and freeze out.  In
this model, the interacting component of the gas gradually decreases
with time, while the free component builds up, such that as
$t\rightarrow\infty$ the entire gas finds itself in a frozen-out
phase.

The initial distribution function we want to study is:
\beq
\tilde{f}_0(\vec{r},\vec{p})=\tilde{n}_0(\vec{r})\,g_0(\vec{p},\vec{r})\,,
\eeq{f0tilde}
where we start with the new density profile
\beq
\tilde{n}_0(\vec{r})=\frac{N_0}{(2\pi R_0^2)^{3/2}}\,
  \frac{R_0^2}{\vec{r}^{\,2}}\,
  \exp\!\left(-\frac{\vec{r}^{\,2}}{2 R_0^2}\right)\,,
\eeq{rr_r2}
and $g_0(\vec{p},\vec{r})$ retains the same Gaussian form as in
Ref.~\cite{csorgo}, Eq.~(\ref{gg}).  Although the proposed density
profile~(\ref{rr_r2}) exhibits an $r^{-2}$ singularity at
$r\rightarrow 0$, it is mathematically well-defined (with a
root-mean-square radius $R_{\mathrm{rms}}=R_0$).  Such distributions
have been studied in astrophysics since the 1970s \cite{1975,1977};
nowadays, generalized Navarro-Frenk-White (gNFW) profiles
\cite{gNFW}, which may have similar properties, are frequently used
to model the spatial density distribution of dark matter halos in
galaxies.
As we will see below, the $r^{-2}e^{-r^2/2R_0^2}$ profile is
 the unique choice required for the model to remain fully analytical. 

Starting with the initial distribution~(\ref{f0tilde}) and following
the BTE evolution, we obtain a distribution function that separates
into two components:
\beq
f(t,\vec{r},\vec{p})
  = \tilde{f}_0\!\left(\vec{r}-\frac{\vec{p}}{m}t,\vec{p}\right)
  = f_{\mathrm{int}}(t,\vec{r},\vec{p})
  + f_{\mathrm{free}}(t,\vec{r},\vec{p})\,,
\eeq{free+int}
where $f_{\mathrm{int}}$ has the equilibrium form~(\ref{nr_sol}),
namely
\beq
f_{\mathrm{int}}(t,\vec{r},\vec{p}) =
  \frac{\tilde{n}(\vec{r},t)}{\left(2\pi mT(t)\right)^{3/2}}
  \exp\!\left(
    -\frac{\left[\vec{p}-mu(t)\vec{r}/R(t)\right]^2}{2mT(t)}
  \right)\,,
\eeq{f_int}
with
\beq
\tilde{n}(\vec{r},t) =
  \frac{N_{\mathrm{int}}(t)}{(2\pi R^2(t))^{3/2}}
  \frac{R(t)^2}{\vec{r}^{\,2}}
  \exp\!\left(-\frac{\vec{r}^{\,2}}{2R^2(t)}\right)\,,
\eeq{n_r2}
where $R(t)$, $T(t)$, $u(t)$ are given by
Eqs.~(\ref{21},\,\ref{23},\,\ref{18}), respectively, and
$N_{\mathrm{int}}(t)$ is the number of particles in the interacting
phase:
\beq
\int d^3r\,d^3p\,f_{\mathrm{int}}(t,\vec{r},\vec{p})
  = N_{\mathrm{int}}(t) = N_0/\beta(t)\,.
\eeq{N_int}
Since the total number of particles is conserved, the number of
particles in the frozen-out phase is:
\beq
N_{\mathrm{free}}(t)
  = N_0 - N_{\mathrm{int}}(t)
  = N_0\,\frac{\beta(t)-1}{\beta(t)}\,.
\eeq{N_free}
Consequently, the number of particles in the interacting phase
decreases with time, and at late times it behaves as $t^{-2}$.
Thus, a complete freeze-out is achieved in our model, as
$N_{\mathrm{free}}(t\rightarrow\infty)\rightarrow N_0$.

\begin{figure*}[h]
\centering
\includegraphics[width=0.9\textwidth]{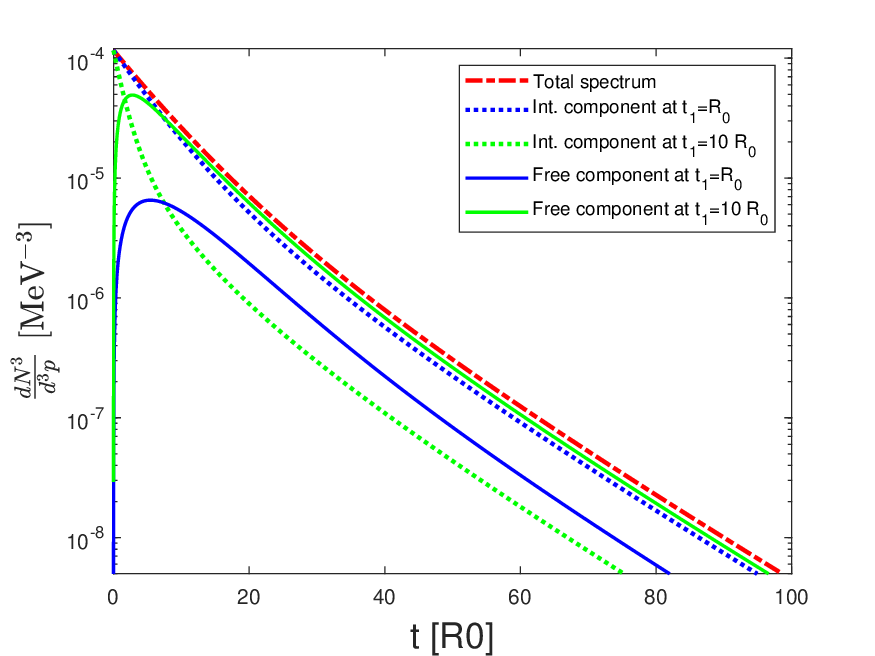}
\caption{Momentum spectrum of the total distribution function (red
  dash-dotted line) and its interacting (dotted lines) and free
  (solid lines) components at selected times.  Simulations represent
  a neutron gas originating from a ``supernucleus'' ($N_0=1000$,
  $R_0=12$~fm) with initial ``mini-Bang'' conditions of $T_0=5$~MeV
  and $u_0=0.1$ (natural units $\hbar = c = 1$).}
\label{spectras}
\end{figure*}

The momentum spectrum of our distribution function is
time-independent, as noted previously, and is given by:
\beq
\frac{dN}{d^3\vec{p}}=
  \frac{N_0}{\left(2\pi m\,T_{0}\right)^{3/2}}\,
  e^{-\frac{\vec{p}^{\,2}}{2m\,T_{0}}}
  \sqrt{\frac{\pi}{2}}\,\frac{T_0}{pu_0}\,
  \mathrm{Erfi}\!\left(\frac{pu_0}{\sqrt{2T_0 T_{\mathrm{eff}}}}\right)\,.
\eeq{N_p_tot}
Although this spectrum is not thermal, as illustrated in
Fig.~\ref{spectras}, it recovers the equilibrium form for zero initial
flow velocity:
\beq
\left.\frac{dN}{d^3\vec{p}}\right|_{u_0=0}=
  \frac{N_0}{\left(2\pi m\,T_{0}\right)^{3/2}}
  \exp\!\left(-\frac{\vec{p}^{\,2}}{2m\,T_{0}}\right)\,.
\eeq{N_p_tot_u00}

Our momentum spectrum consists of two components, and the
contribution of the interacting component can be calculated
straightforwardly:
\beq
\frac{dN_{\mathrm{int}}}{d^3\vec{p}}=
  \frac{N_{\mathrm{int}}(t)\,
        \exp\!\left(-\frac{\vec{p}^{\,2}}{2m\,T(t)}\right)}
       {\left(2\pi m\,T(t)\right)^{3/2}}\,
  \sqrt{\frac{\pi}{2}}\,\frac{T(t)}{pu(t)}\,
  \mathrm{Erfi}\!\left(\frac{pu(t)}{\sqrt{2T(t)T_{\mathrm{eff}}}}\right)\,.
\eeq{N_int_p}
The contribution of the free component is the difference between
Eqs.~(\ref{N_p_tot}) and (\ref{N_int_p}).

These spectra are presented in Fig.~\ref{spectras} for a neutron gas
($m=939.565$~MeV) originating from a ``supernucleus''
($N_0=1000$, $R_0=12$~fm) with initial ``mini-Bang'' conditions of
$T_0=5$~MeV and $u_0=0.1$ in natural units ($\hbar = c = 1$).

The local particle density $n_k(\vec{r},t)$ and the local current
$\vec{j}_k(\vec{r},t)$ at time $t$ are obtained by integrating the
corresponding distribution function over momentum:
\begin{equation}
n_{k}(\vec{r},t) = \int d^3p\,f_{k}(t,\vec{r},\vec{p})\,;\qquad
\vec{j}_{k}(\vec{r},t) = \int d^3p\,\frac{\vec{p}}{m}\,
  f_{k}(t,\vec{r},\vec{p})\,,
\label{14}
\end{equation}
where $k$ indicates either the total system or its interacting or
free components.  Following the Eckart definition, the local flow
velocity for each component is:
\beq
\vec{v}_{k}(\vec{r},t)=\vec{j}_{k}(\vec{r},t)/n_{k}(\vec{r},t)\,.
\eeq{local_flows}

For the interacting component, the local density is given by
Eq.~(\ref{n_r2}), i.e.\ $n_{\mathrm{int}}(\vec{r},t)=\tilde{n}(\vec{r},t)$,
and the local flow velocity by Eq.~(\ref{flow_vel}),
$\vec{v}_{\mathrm{int}}(\vec{r},t)=u(t)\vec{r}/R(t)$.

The total particle density can also be obtained analytically:
\begin{align}
n_{\mathrm{tot}}(\vec{r},t)
  &= \int d^3p\;\tilde{f}_0\!\left(\vec{r}-\frac{\vec{p}}{m}t,\vec{p}\right)
   = \left(\frac{m}{t}\right)^{\!3}
     \int d^3x\;\tilde{f}_0\!\left(\vec{x},\frac{m}{t}(\vec{r}-\vec{x})\right)
\nonumber\\
  &= \frac{N_0\,
       \exp\!\left(-\dfrac{r^2}{2\left(R^2(t)-(R_0+u_0 t)^2\right)}\right)}
      {\left(2\pi\left(R^2(t)-(R_0+u_0 t)^2\right)\right)^{3/2}}\,
      \sqrt{\frac{\pi}{2}}\,
      \frac{R^2(t)-(R_0+u_0 t)^2}{r(R_0+u_0 t)}
\nonumber\\
  &\quad\times
     \mathrm{Erfi}\!\left(
       \frac{r}{\sqrt{2}\,R(t)}\,
       \frac{R_0+u_0 t}{\sqrt{R^2(t)-(R_0+u_0 t)^2}}
     \right)\,.
\label{n_tot_r}
\end{align}
The relation $R^2(t)-(R_0+u_0 t)^2=T_0 t^2/m$ is useful for
illustrating the time evolution.  In the limit $t\rightarrow 0$ we
recover the initial equilibrium density distribution~(\ref{rr_r2}):
\beq
\left.n_{\mathrm{tot}}(\vec{r},t)\right|_{t\rightarrow 0}
  \rightarrow
  \frac{N_0}{(2\pi R_0^2)^{3/2}}\,\frac{R_0^2}{r^2}
  \exp\!\left(-\frac{r^2}{2R_0^2}\right)
  = \tilde{n}_0(\vec{r})\,.
\eeq{n_tot_0}

\begin{figure*}[htb]
	\centering
	\includegraphics[width=0.9\textwidth]{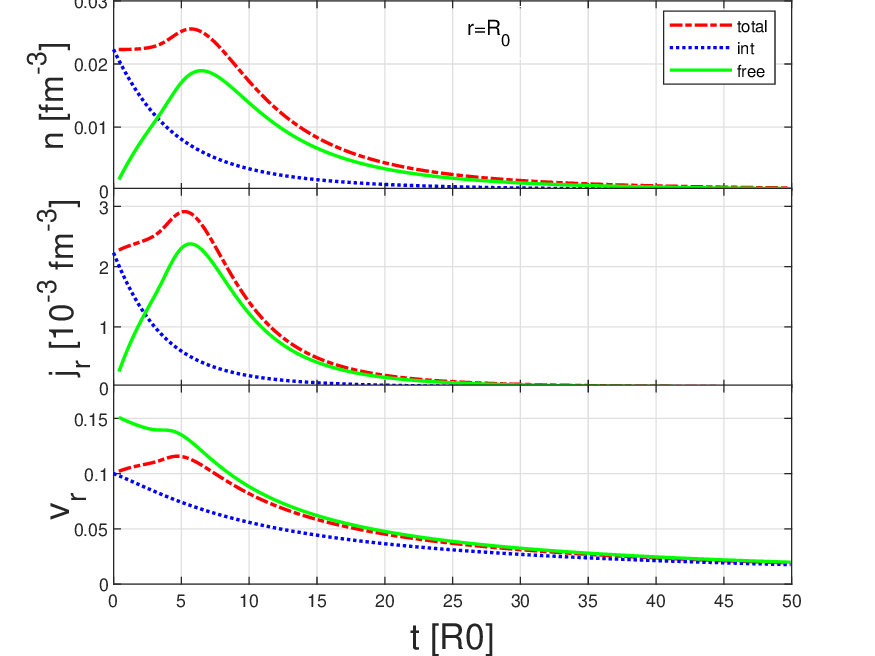}
	\caption{The evolution of the particle densities (upper subplot),
		radial flows (middle subplot) and radial Eckart flow velocities
		(lower subplot) for the whole system (dash-dotted line), and its
		interacting (dotted line) and free (full line) components at
		$r=R_0$ distance from the center.  These calculations are
		performed for the same system as in Fig.~\ref{spectras}.}
	\label{flows}
\end{figure*}

Similarly, using Eq.~(\ref{14}), the total particle flow can be
calculated analytically:
\begin{align}
\vec{j}_{\mathrm{tot}}(\vec{r},t)
  &= n_{\mathrm{tot}}(\vec{r},t)
     \left(1+\frac{R_0}{R_0+u_0 t}
     \frac{R^2(t)-(R_0+u_0 t)^2}{r^2}\right)\frac{\vec{r}}{t}
\nonumber\\
  &\quad
   - \frac{N_0\,\exp\!\left(-\dfrac{r^2}{2R^2(t)}\right)}
          {(2\pi R^2(t))^{3/2}}\,
     \frac{R^2(t)}{r^2}\,\frac{R_0}{R_0+u_0 t}\,\frac{\vec{r}}{t}\,.
\label{J_tot_r}
\end{align}
The $t\rightarrow 0$ limit is correct:
\beq
\left.\vec{j}_{\mathrm{tot}}(\vec{r},t)\right|_{t\rightarrow 0}
  \rightarrow \tilde{n}_0(\vec{r})\,u_0\vec{r}/R_0\,.
\eeq{J_tot_0}

\begin{figure*}[htb]
	\centering
	\includegraphics[width=\textwidth]{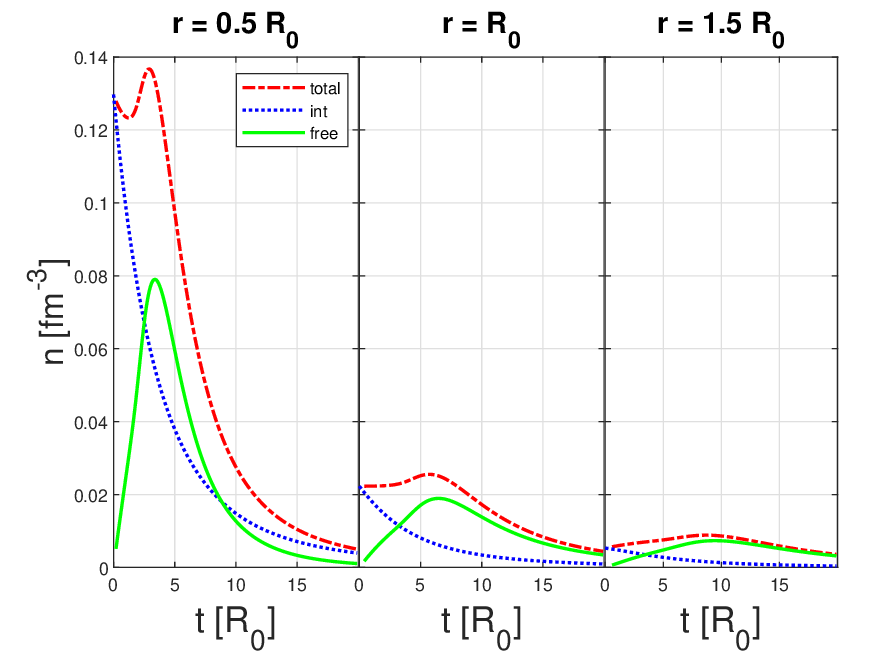}
	\caption{The evolution of the particle densities at different distances from the center of the system: $r=0.5 R_0$ (left subplot),
		$r=R_0$ (middle subplot) and $r=1.5 R_0$
		(right subplot) for the whole system (dash-dotted line), and its
		interacting (dotted line) and free (full line) components.  These calculations are
		performed for the same system as in Fig.~\ref{spectras}.}
	\label{shell}
\end{figure*}

The local density and current for the free component are determined
by the difference between the total and interacting components.  The
time evolution of all these local quantities at a distance $R_0$ from
the center is illustrated in Figs.~\ref{flows} and \ref{shell}.

These results show what could be described as a "FO shell": as the system expands, a shell of matter moves outward from the center (see Fig.~\ref{flows}, middle subplot), and by the time the maximum of the total particle density reaches $r = 0.5 R_0$, more than a half of the particles are in the free component; and by the time the local maximum reaches $r = 1.5 R_0$ the absolute majority of particles have already frozen-out (see Fig.~\ref{shell}).  As seen in the lower subplot of Fig.~\ref{flows}, the free
component expands more rapidly than the interacting one, especially at
early times; consequently, the gas freezes out faster than it dilutes.

Coming back to the concept of escape probability, Eq. (\ref{Pesc}). In our model we can actually obtain it analytically from eqs. (\ref{f0tilde},\ref{free+int},\ref{f_int}): 
\beq
\mathcal{P}_{\rm esc}(t,\vec r,\vec p)
= 1 - \frac{f_{\rm int}(t,\vec r,\vec p)}{f(t,\vec r,\vec p)}
= 1-\frac{\left(\vec{r}-\frac{\vec{p}}{m}t\right)^2}{\vec r^2} =
2\frac{p}{m}\frac{t}{r}\cos(\theta_{pr}) -\frac{p^2}{m^2}\frac{t^2}{r^2}
\,,
\eeq{Pesc1}
where $\theta_{pr}$ is the angle between particle momentum and the radial direction.
At the early times, before most of the particles become non-interacting, for our non-relativistic particles the second term in the above expression can be neglected since $p \ll m$, and thus we obtain a simplified expression:
\beq
\mathcal{P}_{\rm esc}(t,\vec r,\vec p)
\simeq
2\frac{p}{m}\frac{t}{r}\cos(\theta_{pr})
\,.
\eeq{Pesc2} 
There is an obvious problem here, which shows some restriction of our analytical modeling, namely that for large angles, i.e., for particles moving toward the center of the system, $\cos(\theta_{pr})$ and thus the whole $\mathcal{P}_{\rm esc}$ becomes negative. This reflects a well-known effect in the FO simulations, that the particles moving backward, back to the dense interaction region of the fireball, can not (and physically should not) freeze out, only those moving outwards should \cite{cut-Jutt,Bugaev:1999wz,Anderlik:1998cb,cut-Jutt-M1,cut-Jutt-M2,HIP-Magas-99,Magas:1999zm,Csernai:2004kq}.  Furthermore, escape probability proportional to $\cos(\theta_{pr})$ has been proposed and used in several papers \cite{Anderlik:1998cb,cut-Jutt-M2,HIP-Magas-99,Magas:1999zm,Csernai:2004kq}.   

From an experimental point of view, when we measure particles at distance and time which are going to $\infty$, all the measured particles are free streaming in the outward radial direction, i.e.,
$\cos(\theta_{pr})\simeq 1$ and the time then these are detected at some distance $r$ is such that $r/t \simeq v= p/m$. Thus, from eq. (\ref{Pesc1}), we obtain
\beq
\mathcal{P}_{\rm esc}(t\rightarrow \infty,r\rightarrow \infty)
\simeq 2 - 1 = 1\,,
\eeq{Pesc3}
i.e., all the particles are in the free phase, as it should be.

%%====================================================================
\section{Summary}\label{s3}
%%====================================================================

To summarize, the BTE with a vanishing right-hand side describes two
distinct physical regimes: the collisionless FO regime and thermal
equilibrium.  Therefore, its general solution can be expressed as a
superposition of these two components, as shown in
Eq.~(\ref{2comp}).  We have developed an analytical model for a
Maxwell-Boltzmann gas, initially in local equilibrium, that expands
and freezes out simultaneously in full accordance with the BTE.  Our
results demonstrate how the number of particles in the interacting
component decreases with time while the free component builds up,
generating a characteristic "FO shell".  This simple analytical
solution, a toy model where one can easily play with model parameters,
may help interested researchers from the fields of astrophysics and
heavy-ion collisions to better understand such a complex phenomenon
as FO.

%%====================================================================
\backmatter
%%====================================================================

\bmhead{Acknowledgements}
This work is supported by MICIU/AEI/10.13039/ 501100011033 through the
grant PID2023-147112NB-C21 and through the Maria de Maeztu Center of
Excellence award to the Institute of Cosmos Sciences, grant
CEX2024-001451-M.

During the preparation of this work the author used Claude to improve
the language and flow of the manuscript.  After using this
tool/service, the author reviewed and edited the content as needed and
takes full responsibility for the content of the published article.

%%====================================================================
\section*{Declarations}
%%====================================================================

\begin{itemize}
\item \textbf{Funding.}
  MICIU/AEI/10.13039/501100011033, grant PID2023-147112NB-C21;
  Maria de Maeztu Centre of Excellence, grant CEX2024-001451-M.
\item \textbf{Conflict of interest.}
  The author declares no competing interests.
\item \textbf{Data availability.}
  No datasets were generated or analysed during the current study.
\item \textbf{Code availability.}
  The MATLAB script used to generate the figures is available from
  the author on reasonable request.
\item \textbf{Author contribution.}
  V.M. is the sole author and is responsible for all aspects of
  this work.
\end{itemize}

%%====================================================================
%% References
%% Use sn-mathphys-num.bst (included in the template package).
%% Format: Author(s), Journal Volume, page (year)
%% For books: Author(s), Title, Publisher, place (year)
%%====================================================================

%%===========================================================================================%%
%% If you are submitting to one of the Nature Portfolio journals, using the eJP submission   %%
%% system, please include the references within the manuscript file itself. You may do this  %%
%% by copying the reference list from your .bbl file, paste it into the main manuscript .tex %%
%% file, and delete the associated \verb+\bibliography+ commands.                            %%
%%===========================================================================================%%

\bibliography{sn-bibliography-magas}% common bib file

\end{document}